\PassOptionsToPackage{prologue,dvipsnames,table}{xcolor}

\documentclass[10pt,journal,compsoc]{ieee/IEEEtran}

\usepackage{longtable}
\usepackage{booktabs}
\usepackage{balance}
\usepackage{url}
\usepackage{subcaption}
\usepackage{etc}
\usepackage{orcidlink}
\usepackage{multirow}
\usepackage{makecell}
\usepackage{float}
\usepackage{multicol}
\usepackage{siunitx}
\usepackage[most]{tcolorbox}
\usepackage{minted}
\setminted{
  fontsize=\scriptsize,
  breaklines=true,
  breakanywhere=true,
  breaksymbolleft=\raisebox{0.8ex}{\scriptsize\ensuremath{\hookrightarrow}},
  frame=lines,
  framesep=2mm,
  autogobble
}

\begin{document}

\title{
Does Training-free 
Delegation Improve Cost Efficiency in Multi-Agent Software Engineering Systems? An Empirical Study}

\author{Mootez~Saad\,\orcidlink{0009-0008-8159-3632},
        Mohammad~Masudur~Rahman\,\orcidlink{0000-0003-3821-5990},
        and~Tushar~Sharma\,\orcidlink{0000-0002-0538-052X}%
\IEEEcompsocitemizethanks{\IEEEcompsocthanksitem M.~Saad, M.~M.~Rahman, and T.~Sharma are with the Faculty of Computer Science, Dalhousie University, Halifax, NS, Canada.\protect\\
E-mail: \{mootez, masud.rahman, tushar\}@dal.ca}%
}

\maketitle

\thispagestyle{plain}
\pagestyle{plain}

\begin{abstract}
Large language model agents are increasingly used for software engineering (SE) tasks, but relying solely on frontier models incurs high costs. Prior work reduces these costs by delegating subtasks to cheaper models via learned routing policies, which require costly task-specific trajectory data, or fixed roles, which hinder generalizability. Consequently, little is known about training-free, role-free delegation across distinct SE tasks. We conduct a controlled empirical study comparing two settings with the same frontier model, and environment, differing only in whether the model can act as an orchestrator offloading subtasks to cheaper, read-only, ephemeral delegates from a three-model pool. Across two orchestrators on issue resolution (SWE-Bench Pro) and code review (c-CRAB), we show that delegation reduces median execution costs by 13.0\%--13.6\% and 44.8\%--82.6\%, respectively, with no statistically significant change in performance. We find that these savings stem primarily from shorter orchestrator trajectories, with less command repetition and closing-step looping. Delegation is also selective: orchestrators favor specific delegates and adapt what they offload across tasks and models. Our findings demonstrate that training-free delegation lowers SE agent costs without rigid workflows, motivating task-aware delegation and trajectory-level evaluation.

\end{abstract}

\section{Introduction}
\label{sec:introduction}
Agents powered by large language models (\llm{}s) are increasingly used to automate software engineering (\swe{}) tasks. By combining \llm{}s with a harness and external tools, these agents operate through an iterative loop of reasoning, acting, and observing~\cite{Yao2023react}. For instance, to resolve a software issue, an agent may explore a repository, reproduce a failure, modify source files, and run tests before submitting a patch. This agentic approach has been applied to \swe{} activities such as code review~\cite{zhang2026code, tang2024-codeagent}, test generation~\cite{jain2025testforge}, and migration~\cite{ferenczi2026agentic}, driving the rapid integration of agents into developer tooling. However, their growing adoption has also raised concerns about their operational costs.

In Stack Overflow's 2025 developer survey~\cite{stackoverflow2025developers}, $53.3\%$ of developers reported that the costs of AI agents are a barrier to adoption. Recent industry reports also show that companies have begun rationing AI usage to curb rising costs~\cite{Olson2026corporate}, with one enterprise reportedly spending \$500M in a single month on Claude AI~\cite{axios2026aisticker}. These figures show that operational cost is a pressing barrier to adopting agentic solutions in the software engineering industry.

Current \swe{} agentic architectures rely exclusively on frontier models to execute entire workflows end-to-end to maximize performance~\cite{applis_unified_2025, arora2024masai, yang2024swe}. The rationale is that higher parameter counts correlate with stronger performance, as indicated by scaling laws~\cite{kaplan2020scaling, hoffmann2022training}. However, using a frontier model for every step wastes compute when subtasks vary widely in scope and complexity. For instance, Xia~\etal{}~\cite{Xia2018} tracked $78$ professional developers and found that, on average, developers spend $57.62\%$ of their time on code comprehension and only $5.02\%$ on editing code. Relying on a single frontier model for every subtask, from high-level architectural planning to localized file inspection and lookups, is therefore inefficient.

\begin{figure}[htbp]    
    \begin{subfigure}[t]{\columnwidth}
        \centering
        \includegraphics[width=.45\columnwidth]{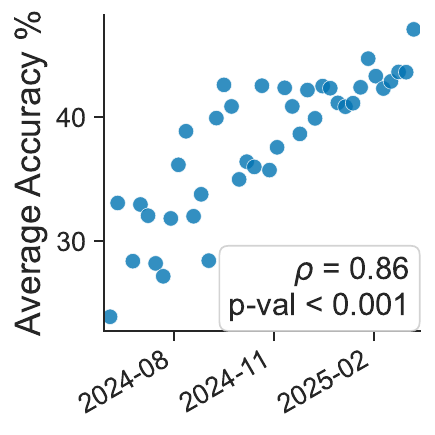}
        \caption{Performance evolution of models of size $\leq 32$B on OpenLLM Leaderboard v2.}
        \label{fig:openllmv2_performance_evo}
    \end{subfigure}
    
    \begin{subfigure}[t]{\columnwidth}
        \includegraphics[width=\columnwidth]{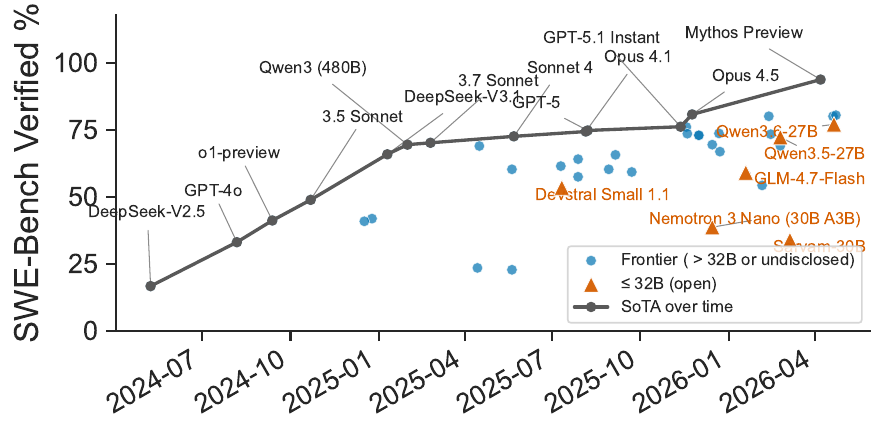}
        \caption{Performance evolution of models on the SWE-Bench Verified benchmark.}
        \label{fig:sweb_verified}
    \end{subfigure}
    
   \caption{Performance evolution of language models on (a) a single-turn benchmark (OpenLLM Leaderboard v2, models $\leq 32$B parameters) and (b) a multi-step agentic benchmark (SWE-Bench Verified, comparing frontier models with open $\leq 32$B models).
   }
    \label{fig:both_images}
\end{figure}

In parallel, recent generations of small models ($\leq 32$B parameters)\footnote{There is no consensus on the definition of a small model. We use $32$B as a pragmatic threshold.} have improved steadily on single-turn benchmarks through early 2025, as shown on the OpenLLM Leaderboard v2 in Figure~\ref{fig:openllmv2_performance_evo}~\cite{Fourrier2024}. On complex, multi-step agentic tasks (Figure~\ref{fig:sweb_verified}), frontier models still hold the lead, though recent small models are no longer drastically behind given their much smaller size.

These observations motivate a different approach to building \swe{} agentic systems. Rather than serving as the sole executor, the frontier model can also act as an \emph{orchestrator}. At runtime, it can dynamically route tightly scoped, localized subtasks to smaller models, reserving its expensive reasoning for the most complex steps. Dynamic task delegation therefore offers a practical strategy for building cost-effective, capable \swe{} agentic systems.

Recent studies have explored delegation to improve agentic efficiency, including dynamic sub-agent creation, learned task decomposition and routing, and role-specialized agents for \swe{} activities~\cite{Ruan-AOrchestra2026,Cui-Orchestra2026,Zhang-SWEEdit2026}.
Although these approaches show promise in reducing costs while maintaining performance, they often evaluate delegation alongside other architectural mechanisms, making its isolated effect difficult to measure. Furthermore, they typically rely on \emph{trained} delegation policies or predefined agent roles. Training requires costly trajectory collection and retraining, creating a barrier to adopting delegation in existing workflows. Meanwhile, predefined roles introduce rigidity by restricting delegation to activities chosen in advance, which is particularly limiting in \swe{} where tasks vary widely and useful subtasks emerge only during execution. Recent work already shows the value of adapting agentic workflows to individual \swe{} tasks at runtime without training~\cite{xia2025live}.

These limitations motivate investigating whether training-free delegation without fixed roles can improve agentic efficiency. Because prior work provides limited isolated evidence, it remains unclear whether this simpler approach reduces execution costs while maintaining task performance. To address this gap, we conduct a controlled empirical study comparing \swe{} agents with and without access to delegation. We examine how allowing the orchestrator to decide when and what to delegate affects task performance, execution cost, and orchestrator behavior.

The contributions of this work are as follows:
\begin{itemize}
	\item \textbf{A controlled empirical study of training-free delegation in \swe{} agents.}
	We investigate the impact of delegation to cheaper models in isolation, without learned routing policies or predefined agent roles. Our study spans two distinct \swe{} tasks, issue resolution and code review, without imposing task-specific workflows.

    \item \textbf{Empirical evidence of the cost-effectiveness of training-free delegation.}
    We show that delegation reduces median execution costs by 13.0\%--13.6\% on issue resolution and 44.8\%--82.6\% on code review, with statistically significant cost reductions and no statistically significant change in task performance across all configurations.

    \item \textbf{Trajectory-level insights into the impact of delegation.}
	We identify reduced orchestrator activity as the primary driver of cost savings under delegation. We further show that delegation changes how orchestrators execute \swe{} tasks, with shorter trajectories, less command repetition, and less looping in closing steps.

    \item \textbf{Characterization of autonomous delegation behavior.}
	We examine how orchestrators choose delegates, what subtasks they delegate, and how they define their scope. We find that orchestrators favor certain delegates and adapt their delegation decisions to the task at hand. These patterns also vary across orchestrators, highlighting the importance of task- and model-aware delegation strategies.
\end{itemize}

\textbf{Replication package:} Our replication package, including source code and analysis scripts, is available online~\cite{replication}.
\section{Methodology}
In this section, we describe the agent harness used in our controlled experiments and the communication specification governing orchestrator--delegate interactions.

\subsection{Agent Harness Design}
Our goal is not to propose an optimal delegation architecture, but to evaluate training-free delegation in a controlled setting and measure its impact on task performance, execution cost, and agent behavior.

\begin{figure}[!ht]
    \centering
    \includegraphics[width=\columnwidth]{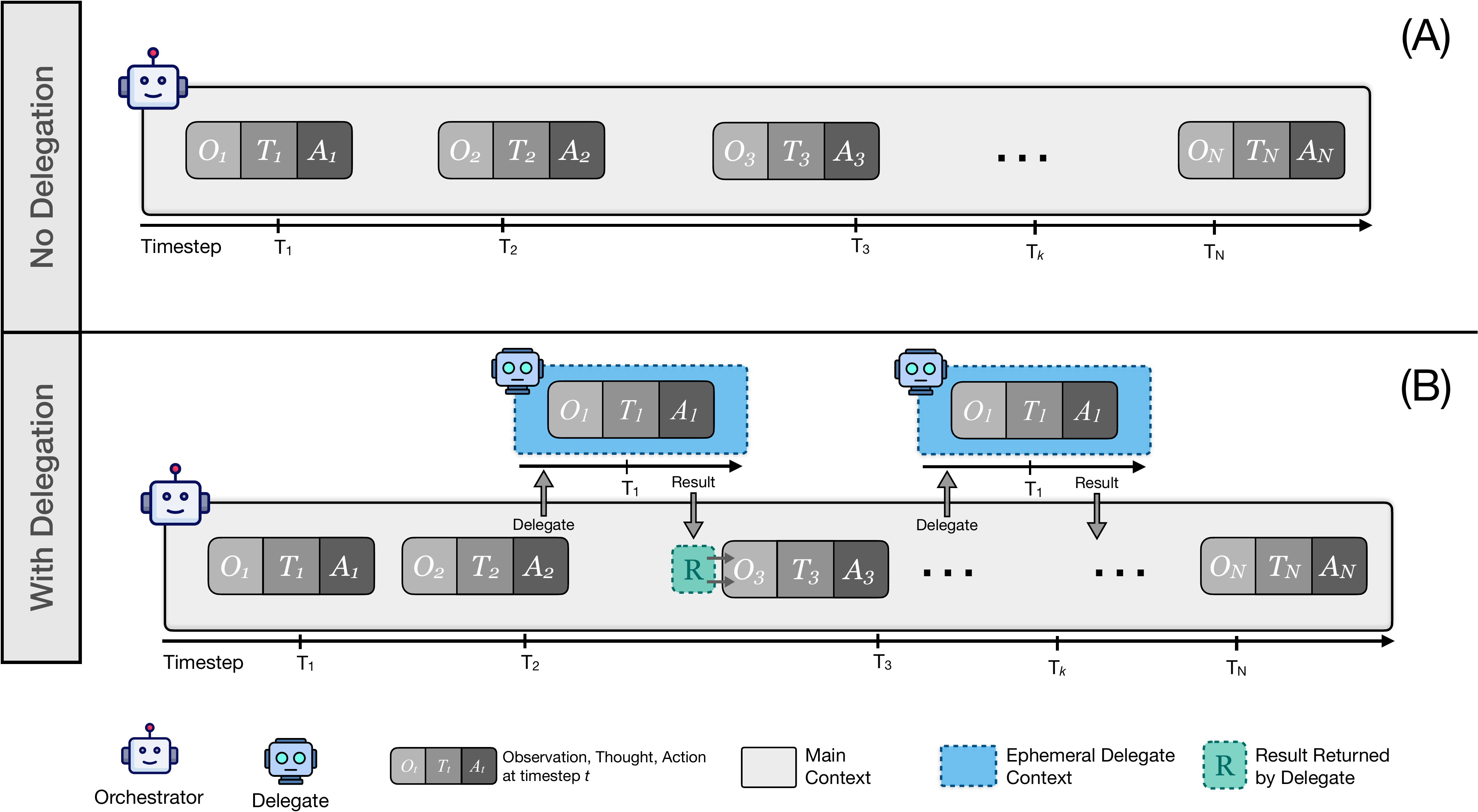}
    \caption{Overview of the agent harness architecture in the (A) baseline (No Delegation) and (B) delegation (With Delegation) settings. Each timestep includes an observation ($O_t$), thought ($T_t$), and action ($A_t$). In (B), each delegate runs in an ephemeral context and returns only its final result ($R$) to the orchestrator's main context.}
    \label{fig:harness_overview}
\end{figure}

Figure~\ref{fig:harness_overview} illustrates the agent harness across both experimental settings. In the baseline (\emph{No Delegation}) setting (Subfigure A), a frontier model interacts with the repository environment through a ReAct loop~\cite{Yao2023react} using two tools: \texttt{bash} to execute shell commands and \texttt{submit\_result} to end the run and return the deliverable.

In the delegation (\emph{With Delegation}) setting (Subfigure B), the same frontier model acts as an \emph{orchestrator} that retains all baseline capabilities while gaining access to a pool of smaller, cheaper delegates. The orchestrator maintains the overall plan and decides dynamically at each step whether to act directly via \texttt{bash}, delegate a bounded subtask to a model from the pool, or submit the final deliverable. It makes this choice in context from a prompt table listing each delegate's capability description and token pricing (with rows randomly shuffled per run), without a trained routing policy.

We adopt a minimal harness inspired by \textsc{mini-swe-agent} (a lightweight, bash-only descendant of SWE-agent~\cite{yang2024swe}) for two reasons. First, it imposes no predefined workflow or task-specific pipeline, allowing the model to adapt its actions across distinct \swe{} tasks. Second, sharing the same ReAct loop and execution environment across both settings isolates the effect of delegation from confounding design choices.

\subsection{Orchestrator--Delegate Communication}
\label{sec:orchestrator-delegate-communication}

\begin{figure}[!h]
    \centering
    \includegraphics[width=\columnwidth]{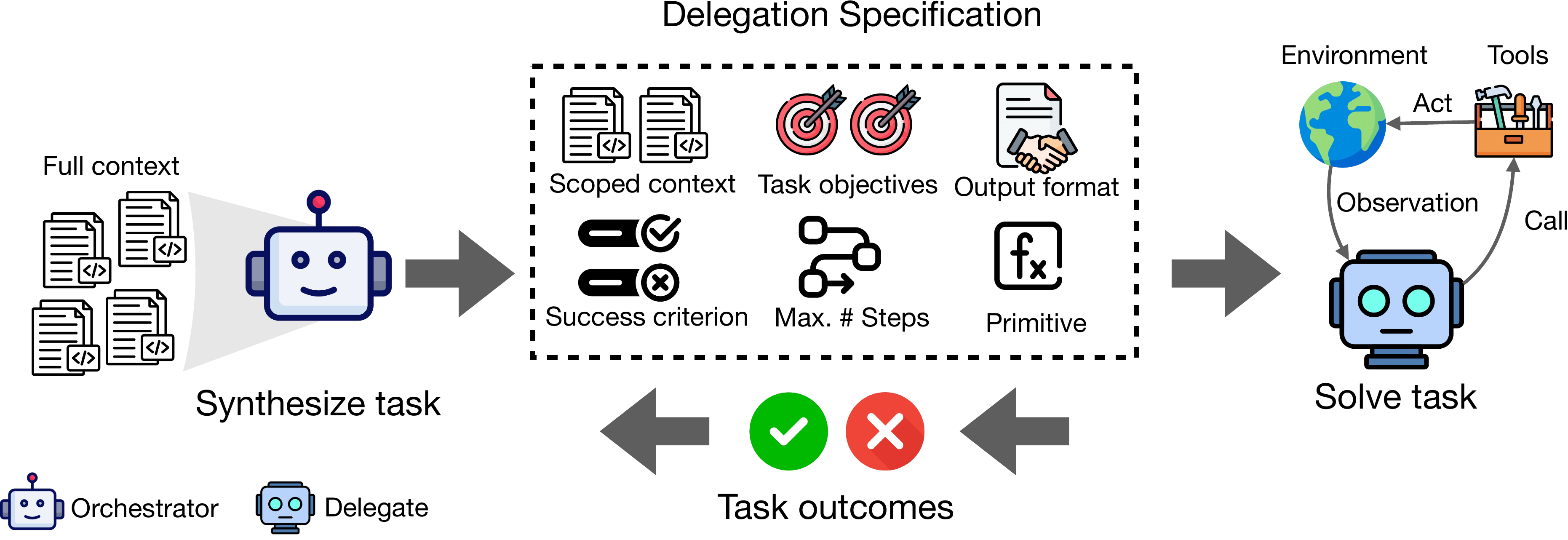}
    \caption{Orchestrator--delegate communication protocol. The orchestrator synthesizes a six-parameter delegation specification from the full repository context, and the delegate executes the scoped subtask.
    }
    \label{fig:task_delegation}
\end{figure}

Figure~\ref{fig:task_delegation} illustrates the communication protocol between the orchestrator and a delegate. To offload a subtask, the orchestrator invokes \texttt{delegate\_task} with a structured six-parameter \emph{delegation specification}---scoped context, task objectives, success criterion, output format, step budget, and task primitive---to keep subtasks well-scoped for smaller models.

Upon invocation, the delegate runs an independent ReAct loop until it meets the objective or exhausts its step budget, then returns only its final outcome to the orchestrator. As shown in Figure~\ref{fig:harness_overview}, each delegate operates in an \emph{ephemeral delegate context}: its intermediate trajectory is discarded upon completion and never enters the orchestrator's history, insulating the orchestrator's context window from token growth and extra cost.

Because smaller models are more prone to hallucination~\cite{Min2023, Ravichander2025}, we restrict delegates to \emph{read-only} operations through their system prompt (with one verification exception under \emph{Task primitives} below). If a delegate fails to complete the subtask or exhausts its step budget, the orchestrator may re-delegate up to two times or handle the subtask directly.
\begin{table}[t]
\centering
\caption{Task primitives available to the orchestrator. Every \texttt{delegate\_task}
call carries exactly one primitive, which declares the kind of subtask the delegate
is asked to perform.}
\label{tab:task-primitives}
\rowcolors{2}{gray!10}{white}{
\renewcommand{\arraystretch}{1.2}
\begin{tabular}{@{}l p{0.7\columnwidth}@{}}
\toprule
\textbf{Primitive} & \textbf{Description} \\
\midrule
\textsc{Locate}         & Find the source of something such as a file, a symbol, or the places a symbol is used. \\
\textsc{ReadSummarize} & Read a given file, function, or class and report what it does. \\
\textsc{trace}          & Follow a call chain or data flow across files to see how execution or a value reaches a point. \\
\textsc{RunTests}      & Run a given test selector and report the outcome, including failure output. \\
\textsc{VerifyPatch}   & Apply a draft diff and run the relevant tests to check whether it holds. \\
\textsc{Explain}        & Explain an observed behavior, grounded in the code the delegate has read. \\
\textsc{General}        & Fallback for a subtask that fits none of the above. \\
\bottomrule
\end{tabular}
}
\end{table}
{\setlength{\parskip}{0pt}

\textbf{Scoped context.}
The orchestrator specifies a subset of repository paths (\eg{} candidate files) as a prompt-level focus boundary, guiding the delegate's search space and limiting context pollution in smaller models~\cite{Saad2025hierarchical}. Because delegates share the container environment, repository-wide access remains available as a fallback if the orchestrator omits a needed file.

\textbf{Task objectives and success criterion.}
The orchestrator specifies what the delegate must accomplish and the observable condition for completion. Fine-grained specifications improve \llm{} performance~\cite{DeAraujo2024functionality} and let the orchestrator verify returned outcomes even though the delegate's intermediate trajectory is discarded.

\textbf{Output format.}
Because structured communication reduces ambiguity between collaborating agents~\cite{Hong2024MGPT, Chen2024}, the orchestrator defines the required structure for each delegate's response.

\textbf{Step budget.}
The orchestrator sets a step budget capping the maximum number of steps a delegate may take, since models with lower per-token prices can still incur higher total costs if allowed unbounded tokens and interactions~\cite{Chen2026price}.

\textbf{Task primitives.}
A \emph{task primitive} is an atomic subtask type declared on every \texttt{delegate\_task} call. Inspired by Applis~\etal{}~\cite{applis_unified_2025}, we define seven primitives (Table~\ref{tab:task-primitives}). We do not implement separate tools or routines for them, as all delegates use the same bare-shell interface. Each primitive is a prompt-level abstraction that adds a short execution and reporting hint to the delegate's prompt (\eg{} using search commands to return file and line numbers for \textsc{Locate}, or reporting test failures verbatim for \textsc{RunTests}).

Task primitives serve three goals of our study. First, they keep delegated work atomic and localized for smaller models without fixing agent roles or workflows. Any delegate can run any primitive, the orchestrator chooses primitives at runtime, and \textsc{General} covers subtasks outside the other six. Second, to keep the comparison controlled, the baseline prompt provides the same core primitives as a mental model for structuring direct shell calls. Third, requiring a primitive on each delegation gives us a consistent vocabulary for analyzing what subtasks orchestrators offload across tasks and models.

Because delegates are read-only, the primitives cover investigation and verification while leaving final edits to the orchestrator. The only exception is \textsc{VerifyPatch}, where a delegate may apply an orchestrator-supplied draft diff (\eg{} via \texttt{git apply}) solely to run tests and report the outcome.

\section{Experiments}
The goal of this study is to evaluate how training-free delegation in multi-agent \swe{} systems affects task performance, execution cost, and orchestrator behavior.
Toward this goal, we formulate the following research questions.
\begin{itemize}
\item[\textbf{RQ1}] \textit{How does training-free multi-agent delegation affect task performance on \swe{} tasks?} \\
    This research question evaluates whether enabling multi-agent delegation changes downstream task performance relative to a single-agent baseline.

\item[\textbf{RQ2}] \textit{To what extent does training-free multi-agent delegation reduce execution costs on \swe{} tasks?} \\
    The central hypothesis of this work is that delegating bounded subtasks to smaller models will reduce overall expenses because their token prices are lower than those of frontier models. This question evaluates this hypothesis and quantifies the resulting cost reductions.

\item[\textbf{RQ3}] \textit{What factors drive execution costs under multi-agent delegation?} \\
    This question examines how orchestrator activity, trajectory length, and recurring execution behaviors drive cost differences.

\item[\textbf{RQ4}] \textit{How do untrained orchestrators delegate subtasks?} \\
    Without a trained router or fixed roles, orchestrators must decide autonomously whom to call and what to offload. This question characterizes delegate selection, task primitive usage, and scope specification across benchmarks and orchestrators to inform future multi-agent \swe{} system design.
\end{itemize}

\subsection{Software Engineering Tasks}
To evaluate generalizability across distinct development activities, we select two \swe{} tasks: issue resolution and code review.

\subsubsection{Issue Resolution}
Issue resolution is a resource-intensive \swe{} activity that requires diagnosing defects across a codebase and synthesizing multi-file fixes~\cite{zou2020practitioners, britton2013reversible, hu2024towards}.

For issue resolution, we use SWE-Bench Pro~\cite{deng2025swe} for two reasons. First, compared to earlier variants such as SWE-Bench~\cite{jimenez2024swe} or SWE-Bench Verified~\cite{openai2024swebenchverified}, SWE-Bench Pro demands multi-file modifications and multi-step reasoning. This complexity is essential for studying delegation, as trivial single-step bugs do not require or adequately measure its effects. Second, recent findings highlight substantial data contamination in older variants~\cite{liang2025swebench}, where models may resolve issues through memorization rather than reasoning. SWE-Bench Pro mitigates this threat, supporting a rigorous evaluation of problem-solving capability.

\subsubsection{Code Review}
Code review is a core quality-assurance activity that increasingly bottlenecks development as \swe{} agents generate pull requests faster than humans can review them.

We select code review, evaluated via the c-CRAB benchmark~\cite{zhang2026code}, to evaluate delegation on a contrasting task modality. While issue resolution on SWE-Bench Pro tests a system's ability to synthesize and validate code changes, code review tests its ability to analyze, critique, and identify defects in existing pull requests.

Following prior work~\cite{Gao2026more}, we randomly sample $100$ instances from each benchmark to keep experimental costs manageable.

\subsection{Models Used}
We list the orchestrator and delegate models in Table~\ref{tab:models_pricing}. For orchestrators, we select capable yet budget-feasible frontier models. For example, Haiku 4.5 achieves $39.45\%$ on SWE-Bench Pro~\cite{deng2025swe}, while Kimi 2.6 reaches $58.6\%$ on the SWE-Bench Pro leaderboard~\cite{scaleai2025swebenchpro_lb}. We include both a proprietary model and an open-source model to support generalizability across model categories.

\begin{table}[ht!]
\centering
\caption{Models used in the study, including provider, OpenRouter pricing per one million tokens at the time of experimentation, and assigned role.}
\label{tab:models_pricing}
\resizebox{\columnwidth}{!}{%
\begin{tabular}{@{}llcc@{}}
\toprule
\textbf{Model} & \textbf{Provider} & \makecell{\textbf{Pricing} \\ \textbf{(\$ IN/\$ OUT per 1M)}} & \textbf{Role} \\
\midrule
Haiku 4.5               & Anthropic & 1.00/5.00   & Orchestrator \\
Kimi 2.6                & Moonshot  & 0.55/3.20   & Orchestrator \\
\midrule
Gemma 4 26B A4B         & Google    & 0.06/0.33   & Delegate     \\
Qwen3 30B A3B Instruct  & Qwen      & 0.05/0.19   & Delegate     \\
Nemotron 3 Nano 30B A3B & NVIDIA    & 0.05/0.20   & Delegate     \\
\bottomrule
\end{tabular}%
}
\end{table}

To construct the candidate delegate pool, we apply seven inclusion criteria: (1) at most $32$B parameters, (2) native tool-calling support, (3) a context window of at least $32$K tokens to accommodate long-horizon tasks, (4) paid endpoints only, excluding free-tier models to avoid rate limits and data-privacy concerns (\eg{} training on submitted data), (5) per-token pricing below the cheaper orchestrator so one pool serves both orchestrator configurations, (6) release within the past $18$ months, and (7) non-zero performance on agentic benchmarks such as SWE-Bench Verified~\cite{openai2024swebenchverified} and $\tau$-bench~\cite{yao2024taubench}.

Applying these criteria yields $22$ candidate models. From this pool, we randomly sample three delegates from distinct providers to mitigate provider bias~\cite{Blankenstein2026}. We use a pool of three candidates because prior work shows that dynamic model selection achieves its largest cost-efficiency gains with small pools~\cite{huang2025routereval}, ensuring that delegation is evaluated under a favorable routing configuration.

All models are accessed through OpenRouter. Each run is capped at $250$ orchestrator steps (excluding delegate inner steps) and \$2 in total API cost, applied identically to both the baseline and delegation settings.

\subsection{Evaluation Metrics}

\subsubsection{Performance Metrics}
We measure task performance with each benchmark's established metric. SWE-Bench Pro evaluates a submitted patch by running two test suites on the patched repository: \texttt{FAIL\_TO\_PASS}, the tests that fail before the fix and must pass afterward, and \texttt{PASS\_TO\_PASS}, the tests that already pass and must keep passing. An instance counts as \emph{resolved} only if every test in both suites passes, yielding a binary outcome, and we report the resolution rate (the fraction of instances resolved). c-CRAB evaluates code reviews indirectly by having a separate grading agent implement the review's suggestions and run the test suite. Each instance receives a pass rate $s_i$ equal to the fraction of passing tests. We report both the mean pass rate across instances ($\bar{s}$) and the binary resolution rate (counting an instance as \emph{resolved} when $s_i = 100\%$). Following the original protocol~\cite{zhang2026code}, we use Claude Code equipped with Claude Sonnet 4.6 as the grading agent.

\subsubsection{Cost Metric}
We compute the total cost of a run as:
\[
C_{\text{run}} = \underbrace{\sum_{i \in \mathcal{F}} c_i}_{\text{frontier}} + \underbrace{\sum_{i \in \mathcal{D}} c_i}_{\text{delegates}}
\]

\noindent
where $\mathcal{F}$ denotes the set of frontier-model calls (the solo baseline agent or the orchestrator) and $\mathcal{D}$ denotes the set of delegate calls. In the baseline setting, $\mathcal{D} = \emptyset$.

The cost of each model call $i$ is:
\[
c_i = t_i^{\text{in}} \times p^{\text{in}}_{m_i} + t_i^{\text{out}} \times p^{\text{out}}_{m_i}
\]

\noindent
where:
\begin{itemize}
    \item $t_i^{\text{in}}, t_i^{\text{out}}$: input (prompt) and output (completion) token counts of call $i$.
    \item $m_i$: the model serving call $i$.
    \item $p^{\text{in}}_{m_i}, p^{\text{out}}_{m_i}$: the per-token input and output prices of model $m_i$.
\end{itemize}

\section{Results}
We present the results across two \swe{} benchmarks, SWE-Bench Pro and c-CRAB, and two frontier orchestrators, Haiku 4.5 and Kimi 2.6. We first evaluate whether training-free delegation preserves task performance (RQ1) and reduces execution costs (RQ2). We then examine the factors that influence costs (RQ3), before characterizing how orchestrators select delegates, task primitives, and scopes (RQ4).
\subsection{RQ1: Impact on Performance}
To assess whether offloading subtasks to cheaper models degrades solution quality, we compare the baseline and delegation settings at two levels: aggregate benchmark performance and instance-level outcome transitions. Because both settings evaluate the same instances, we use two-sided paired statistical tests ($\alpha = 0.05$)---McNemar's test for binary resolution outcomes and the Wilcoxon signed-rank test for continuous per-instance test pass rates on c-CRAB---alongside 95\% paired bootstrap confidence intervals.

\subsubsection{Aggregate Performance}
Across all four benchmark--orchestrator configurations, delegation yields no statistically significant change in aggregate task performance (Table~\ref{tab:main-results}).

\begin{table}[ht!]
\centering
\caption{Impact of delegation on task performance compared to the baseline setting ($n=100$ instances per configuration). In c-CRAB, an instance is marked as \emph{resolved} if its test pass rate $s_i$ is $100\%$.}
\label{tab:main-results}
\begin{tabular}{@{}lll S[table-format=2.0] S[table-format=1.3]@{}}
\toprule
 & & & \multicolumn{2}{c}{\textbf{Performance}} \\
\cmidrule(lr){4-5}
Benchmark & Model & Setting & {Resolve\,\%} & {$\bar{s}$} \\
\midrule
\multirow{4}{*}{SWE-Bench Pro}
 & \multirow{2}{*}{Haiku 4.5} & Baseline  & 30 & {--} \\
 &                            & With Delegation & 31 & {--} \\
\cmidrule(l){2-5}
 & \multirow{2}{*}{Kimi 2.6} & Baseline  & 43 & {--} \\
 &                            & With Delegation & 41 & {--} \\
\midrule
\multirow{4}{*}{c-CRAB}
 & \multirow{2}{*}{Haiku 4.5} & Baseline  & 18 & 0.212 \\
 &                            & With Delegation & 15 & 0.199 \\
\cmidrule(l){2-5}
 & \multirow{2}{*}{Kimi 2.6} & Baseline  & 18 & 0.234 \\
 &                            & With Delegation & 19 & 0.251 \\
\bottomrule
\end{tabular}

\end{table}

On SWE-Bench Pro, Haiku 4.5 resolves $30\%$ of instances in the baseline setting and $31\%$ with delegation (difference $+1$ percentage point, 95\% CI $[-6,+9]$, $p=1.00$). Kimi 2.6 resolves $43\%$ and $41\%$ of instances, respectively (difference $-2$ percentage points, 95\% CI $[-9,+5]$, $p=0.79$).

We observe a similar pattern on c-CRAB. With Haiku 4.5, the mean pass rate $\bar{s}$ changes from $0.212$ to $0.199$ (paired difference $-0.013$, 95\% CI $[-0.070,+0.041]$, $p=0.64$), and the resolution rate changes from $18\%$ to $15\%$ ($p=0.45$). With Kimi 2.6, $\bar{s}$ changes from $0.234$ to $0.251$ ($+0.017$, 95\% CI $[-0.035,+0.069]$, $p=0.58$), and the resolution rate changes from $18\%$ to $19\%$ ($p=1.00$).

\begin{takeawaybox}
Training-free delegation yields no statistically significant change in task performance across benchmarks or orchestrators, with point differences within $-2$ to $+1$ percentage points on SWE-Bench Pro and $-0.013$ to $+0.017$ in mean pass rate on c-CRAB.
\end{takeawaybox}

\subsubsection{Outcome Transition Analysis}
\label{transition-analysis}
Aggregate metrics alone cannot show whether the baseline and delegation settings succeed on the same instances or whether regressions on some instances are masked by gains on others. Table~\ref{tab:rq1-transitions} therefore reports instance-level resolution outcomes across all four configurations.

\begin{table}[ht!]
\centering
\caption{Instance-level resolution outcomes for the baseline and delegation settings ($n=100$ instances per configuration). ``Only'' indicates instances resolved by one setting but not the other. Agreement is the percentage of instances with matching outcomes.}
\label{tab:rq1-transitions}
\setlength{\tabcolsep}{3pt}
\renewcommand{\arraystretch}{1.05}
\resizebox{\columnwidth}{!}{%
\begin{tabular}{@{}llrrrrr@{}}
\toprule
Benchmark & Model & Both & \makecell[r]{Delegation\\only} & \makecell[r]{Baseline\\only} & Neither & \makecell[r]{Agreement \\ (\%)} \\
\midrule
SWE-Bench Pro & Haiku 4.5 & 23 & 8 & 7 & 62 & 85 \\
              & Kimi 2.6  & 35 & 6 & 8 & 51 & 86 \\
\midrule
c-CRAB        & Haiku 4.5 & 13 & 2 & 5 & 80 & 93 \\
              & Kimi 2.6  & 15 & 4 & 3 & 78 & 93 \\
\bottomrule
\end{tabular}%
}
\end{table}

On SWE-Bench Pro, the two settings agree on $85\%$ of instances with Haiku 4.5 and $86\%$ with Kimi 2.6. The remaining cases split evenly between gains and regressions. With Haiku 4.5, delegation resolves $8$ instances that the baseline misses, while the baseline resolves $7$ instances that delegation misses. With Kimi 2.6, the corresponding counts are $6$ and $8$. These balanced counts show that the small differences in aggregate resolution rate in Table~\ref{tab:main-results} arise from a limited number of offsetting outcome changes rather than a directional shift in performance.

Agreement is even higher on c-CRAB, where the baseline and delegation settings produce the same resolution outcome on $93\%$ of instances for both orchestrators. With Haiku 4.5, delegation uniquely resolves $2$ instances while the baseline uniquely resolves $5$. With Kimi 2.6, these counts are $4$ and $3$, respectively. As on SWE-Bench Pro, the discordant cases do not consistently favor either setting.

\begin{takeawaybox}
Delegation largely preserves instance-level outcomes, with $85\%$--$93\%$ agreement and roughly balanced gains and regressions across configurations.
\end{takeawaybox}
\subsection{RQ2: Impact on Costs}
To evaluate whether training-free delegation lowers execution costs, we examine aggregate cost reductions, instance-level savings relative to task outcomes, and how total expenditure splits between orchestrators and delegates.

\subsubsection{Aggregate Cost Reductions}
\label{rq2:aggregate-results}
Enabling delegation significantly lowers median execution costs across all four configurations (Table~\ref{tab:rq2-costs}). Because both settings evaluate the same benchmark instances, we test the paired run-cost differences $d_i = C_i^{\text{baseline}} - C_i^{\text{delegation}}$ using an exact one-sided Wilcoxon signed-rank test, where positive values indicate savings. We report the matched-pairs rank-biserial correlation ($r$) as an effect size and apply the Holm correction across the four comparisons~\cite{Holm1979simple}.

\begin{table}[ht!]
\centering
\caption{Execution costs with and without delegation ($n=100$ instances per configuration). Relative reduction is computed from unrounded group medians. The $p$-value column reports exact one-sided Wilcoxon signed-rank $p$-values, and all four comparisons remain significant after Holm correction.}
\label{tab:rq2-costs}
\resizebox{\columnwidth}{!}{%
\begin{tabular}{@{}ll cc c cc@{}}
\toprule
 & & \multicolumn{2}{c}{\textbf{Median cost (USD)}} & & & \\
\cmidrule(lr){3-4}
Benchmark & Model & Baseline & \makecell{With\\delegation} & \makecell{Relative\\reduction} & {$p$-value} & {$r$} \\
\midrule
\multirow{2}{*}{SWE-Bench Pro} & Haiku 4.5 & 1.53 & 1.32 & 13.6\% & $4.0\times10^{-4}$ & $+0.38$ \\
 & Kimi 2.6 & 0.85 & 0.74 & 13.0\% & $0.017$ & $+0.24$ \\
\midrule
\multirow{2}{*}{c-CRAB} & Haiku 4.5 & 0.89 & 0.49 & 44.8\% & $5.1\times10^{-14}$ & $+0.78$ \\
 & Kimi 2.6 & 0.90 & 0.16 & 82.6\% & $7.9\times10^{-19}$ & $+0.89$ \\
\bottomrule
\end{tabular}%
}
\end{table}

On SWE-Bench Pro, median cost reductions are similar for Haiku 4.5 ($13.6\%$) and Kimi 2.6 ($13.0\%$). Savings are substantially larger on c-CRAB, reaching $44.8\%$ with Haiku 4.5 and $82.6\%$ with Kimi 2.6. Thus, the magnitude of the savings depends strongly on both the task and the orchestrator.

\subsubsection{Instance-level savings and task outcomes}
\label{sec:rq2-instance-outcomes}
Aggregate reductions do not establish whether delegation is cheaper for most instances or only for a small number of costly runs. Figure~\ref{fig:rq2-cost-scatter} compares costs for each paired instance. Delegation is cheaper for $70/100$ and $61/100$ SWE-Bench Pro instances with Haiku 4.5 and Kimi 2.6, respectively, and for $83/100$ and $89/100$ c-CRAB instances. On c-CRAB, savings occur across a wide range of baseline costs. On SWE-Bench Pro, the effect is less uniform: some low-cost baseline runs become more expensive with delegation, whereas several baseline runs that reach the \$2 budget cap have delegated counterparts well below the cap.

\begin{figure}[ht!]
    \centering
    \includegraphics[width=.8\columnwidth]{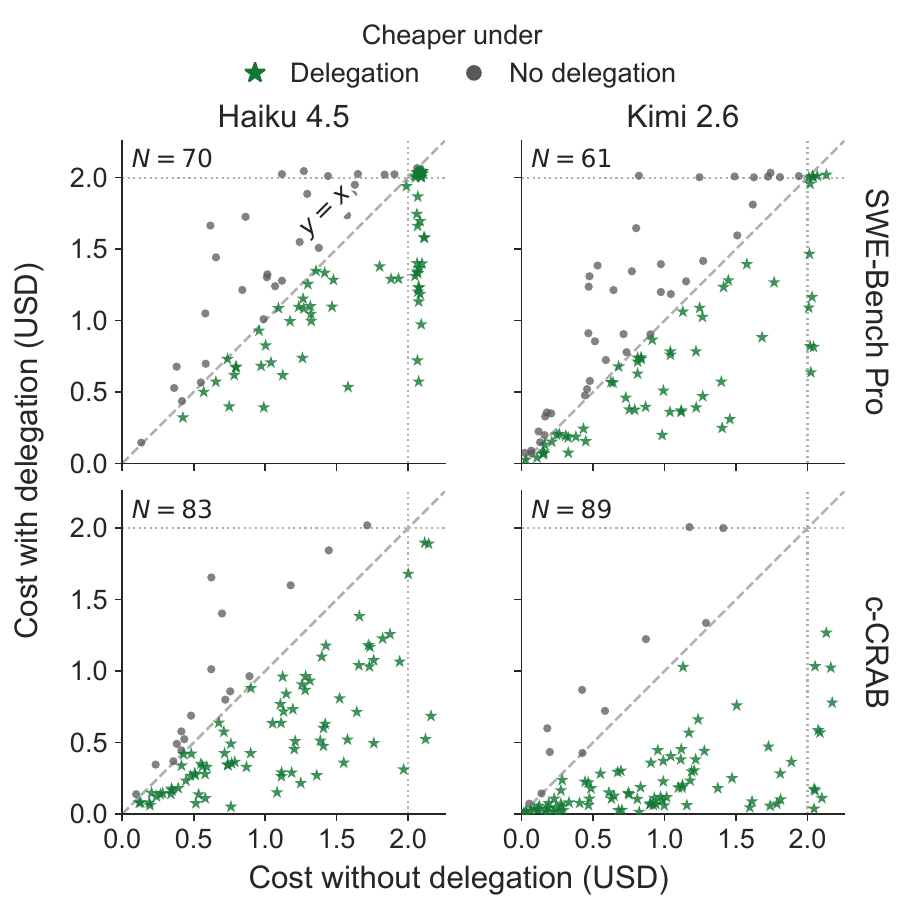}
    \caption{Paired per-instance execution costs with and without delegation ($n=100$ instances per configuration). Green stars below the $y=x$ identity line (count $N$) are cheaper with delegation. Grey circles above the line are cheaper without delegation. Dotted lines mark the \$2 cost cap.}
    \label{fig:rq2-cost-scatter}
\end{figure}

We next examine whether savings also occur when task outcomes are retained. On SWE-Bench Pro, among instances resolved by both settings (Section~\ref{transition-analysis}), delegation is cheaper for $12$ of $23$ instances with Haiku 4.5 and $22$ of $35$ with Kimi 2.6, with median paired savings of \$0.052 and \$0.073, respectively. Thus, savings are not confined to instances where delegation fails to resolve the task.
On c-CRAB, among instances that are cheaper with delegation, the per-instance pass rate $s_i$ is unchanged for $72$ of $83$ instances with Haiku 4.5 and $74$ of $89$ with Kimi 2.6, improves for $6$ and $8$, and degrades for $5$ and $7$, respectively. Hence, lower costs frequently coincide with unchanged measured performance, although savings do not guarantee against regressions.

\subsubsection{Where the Cost is Incurred}
\label{sec:rq2-decomposition}
Although delegation adds model calls, delegates account for a median of only $0.5\%$--$2.4\%$ of per-run spending across configurations, while the orchestrator accounts for the remaining $97.6\%$--$99.5\%$. Table~\ref{tab:rq2-delegate-total} decomposes total spending across all $400$ paired instances. Enabling delegation reduces total costs from \$434.8 to \$313.2, a net saving of \$121.7. The $1{,}299$ delegations themselves cost \$3.58, equivalent to $2.9\%$ of these net savings.

\begin{table}[ht!]
\centering
\caption{Aggregate execution costs, delegate expenditure, and net savings across $100$ paired instances per configuration. Savings and percentages are computed from unrounded values.}
\label{tab:rq2-delegate-total}
\resizebox{\columnwidth}{!}{%
\begin{tabular}{@{}ll rrr rr r@{}}
\toprule
& & \multicolumn{3}{c}{Spend (USD)} & & & \\
\cmidrule(lr){3-5}
Benchmark & Model & Baseline & \makecell{With \\ delegation} & Saved &
\makecell{Delegation \\ count} & \makecell{Delegate\\spend (USD)} &
\makecell{Delegate as \%\\of saving} \\
\midrule
\multirow{2}{*}{SWE-Bench Pro}
 & Haiku 4.5 & 148.7 & 134.6 & 14.1 & 370 &
0.87 & 6.2\% \\
 & Kimi 2.6 & 96.1 & 85.8 & 10.3 & 232 &
0.42 & 4.0\% \\
\midrule
\multirow{2}{*}{c-CRAB}
 & Haiku 4.5 & 98.4 & 62.6 & 35.9 & 413 &
1.64 & 4.6\% \\
 & Kimi 2.6 & 91.6 & 30.2 & 61.4 & 284 &
0.66 & 1.1\% \\
\midrule
\multicolumn{2}{@{}l}{All 400 instances}
 & 434.8 & 313.2 & 121.7 & 1{,}299 &
3.58 & 2.9\% \\
\bottomrule
\end{tabular}%
}
\end{table}

Overall, orchestrator spending falls by \$125.3, more than offsetting the \$3.58 spent on delegates. The costs benefit therefore comes from lower orchestrator spending rather than from shifting large amounts of spending onto the delegate tier. This finding raises the question of \emph{how} access to delegation changes orchestrator execution, which we investigate in RQ3.

\begin{takeawaybox}
Across all four configurations, delegation significantly reduces median costs by $13.0\%$--$82.6\%$ and lowers costs on $61\%$--$89\%$ of paired instances, including when task outcomes are preserved. Because delegates account for only $0.5\%$--$2.4\%$ of per-run spend, savings stem primarily from lower orchestrator expenditure.
\end{takeawaybox}

\subsection{RQ3: Factors Impacting Cost}

RQ2 established that delegation lowers execution cost while delegates account for only $2.9\%$ of net savings (Section~\ref{sec:rq2-decomposition}). However, it does not explain \emph{why} and \emph{how} the orchestrator's expenditure falls, which we examine next.

\subsubsection{Reduction in Orchestrator Activity}

Across all four configurations, delegation lowers orchestrator token consumption by shortening trajectories rather than shrinking per-step inputs (Figure~\ref{fig:rq4-running-total}). As a run progresses, later steps consume more input tokens because the orchestrator reprocesses the accumulated context at each turn, so avoiding late steps yields disproportionately large token savings.

\begin{figure}[ht!]
    \centering
    \includegraphics[width=.8\columnwidth]{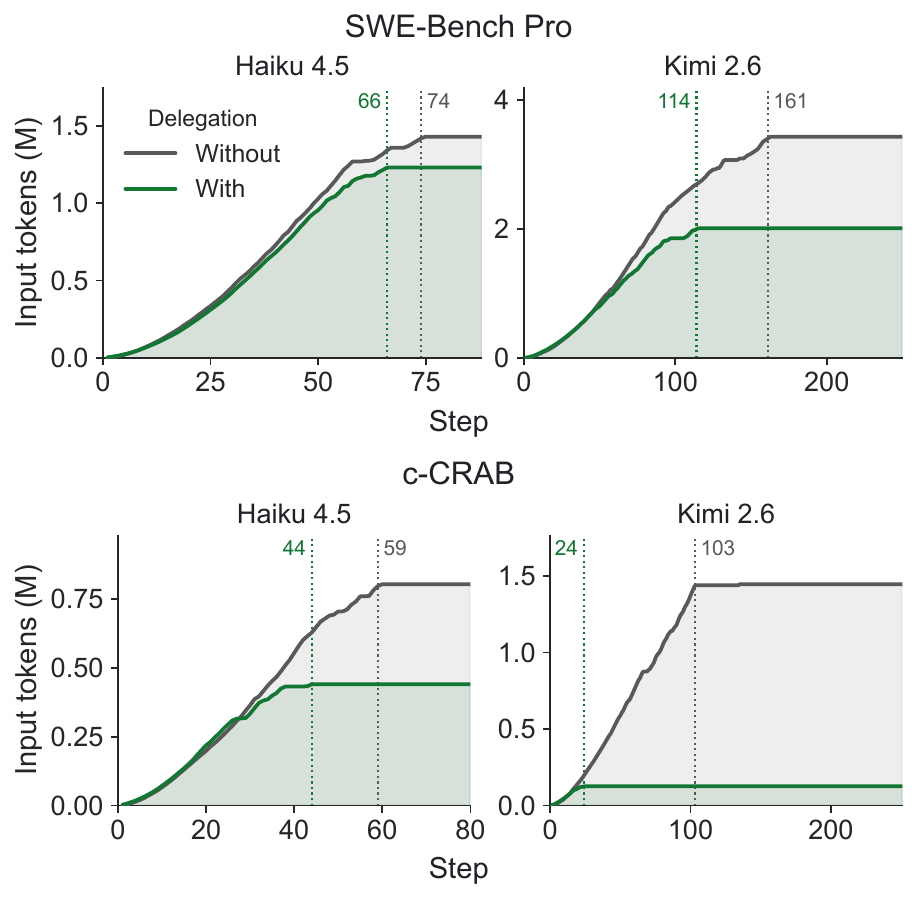}
    \caption{Median cumulative input tokens processed by the orchestrator across $100$ runs per configuration, without (grey) and with (green) delegation. Vertical dotted lines mark the step at which each curve reaches $99\%$ of its final total, indicating where trajectories plateau as runs finish.}
    \label{fig:rq4-running-total}
\end{figure}

With delegation, cumulative input-token curves reach $99\%$ of their final totals earlier than the baseline in every configuration: at steps $66$ versus $74$ with Haiku 4.5 and $114$ versus $161$ with Kimi 2.6 on SWE-Bench Pro, and at steps $44$ versus $59$ and $24$ versus $103$ on c-CRAB, respectively. These reductions are not explained by smaller inputs at individual steps. At matched step indices, delegation processes $4.1\%$ fewer input tokens on SWE-Bench Pro with Haiku 4.5, but $5.0\%$--$23.3\%$ more in the other three configurations. This pattern suggests that avoiding late steps, rather than shrinking per-step inputs, is the main driver of token savings.

Delegation also reduces the number of shell commands issued by the orchestrator across all four configurations (Figure~\ref{fig:rq4-command-reduction}). This check matters because shell commands account for $97.6\%$--$99.1\%$ of orchestrator steps in baseline runs.

\begin{figure}[ht!]
    \centering
    \includegraphics[width=.8\columnwidth]{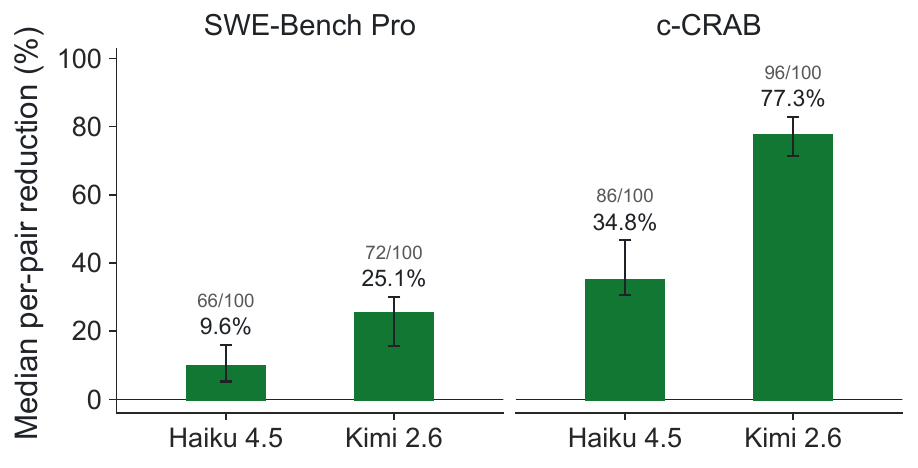}
    \caption{Median per-pair reduction in orchestrator-issued shell commands with delegation relative to the baseline ($n=100$ pairs per configuration). Error bars denote $95\%$ bootstrap confidence intervals, and annotations indicate how many pairs issue fewer orchestrator commands under delegation.}
    \label{fig:rq4-command-reduction}
\end{figure}

On SWE-Bench Pro, the median per-pair reductions in orchestrator-issued commands are $9.6\%$ with Haiku 4.5 and $25.1\%$ with Kimi 2.6. On c-CRAB, they reach $34.8\%$ and $77.3\%$, respectively, with none of the four $95\%$ bootstrap confidence intervals crossing zero. Moreover, the orchestrator issues fewer commands in $66$ to $96$ of the $100$ paired instances depending on the configuration, showing that the reduction is not limited to a few outliers. These reductions mirror the cost savings in RQ2, with the largest drops on c-CRAB (especially with Kimi 2.6), pointing to reduced orchestrator activity as the primary driver of cost savings.

\begin{takeawaybox}
Delegation lowers orchestrator expenditure primarily by cutting the number of steps and shell commands the orchestrator executes ($9.6\%$--$77.3\%$ fewer median commands per pair), rather than reducing input tokens per step.
\end{takeawaybox}

\subsubsection{Exploratory Analysis of Trajectory Behaviors}

The previous analysis shows that delegation shortens orchestrator trajectories by reducing the number of steps and shell commands executed. Yet aggregate step and command counts alone do not explain why one trajectory runs longer and costs more than its paired counterpart. We therefore conduct an exploratory inspection of paired trajectories to identify recurring execution behaviors and test whether their occurrence changes under delegation.

\textbf{Methodology:}
We split the $400$ paired instances into a discovery set of $100$ pairs and a held-out set of $300$ pairs, stratified by configuration. From the discovery set, one author manually inspects $20$ pairs ($40$ trajectories, five pairs per configuration) spanning runs where delegation is much shorter through runs where it is longer. To limit bias, we hide execution costs and present each pair's trajectories in random order.

This inspection identifies nine recurring behaviors (Table~\ref{tab:rq4-behaviour-codes}). Several of these behaviors, notably \emph{repeated writes to one file}, \emph{looping in closing steps}, and repeated commands, echo recent trajectory-level findings that coding agents frequently overwrite code and loop late in execution~\cite{kim2026coherence}. We build rule-based detectors for each behavior, refine them on the discovery set, and freeze them before evaluating the $300$ held-out pairs. These behaviors capture observable actions rather than an exhaustive taxonomy or a judgment on whether individual steps are productive.

\begin{table}[ht!]
\centering
\caption{The nine identified trajectory behaviors and their operational definitions.}
\label{tab:rq4-behaviour-codes}
\footnotesize
\renewcommand{\arraystretch}{1.25}
\begin{tabular}{@{}>{\raggedright\arraybackslash}p{0.33\columnwidth}
                  >{\raggedright\arraybackslash}p{0.60\columnwidth}@{}}
\toprule
Behavior & Definition \\
\midrule
Exactly repeated command & Reissuing a previously answered command without an intervening edit. \\
\hline
Near-repeated command & Repeating an earlier request using different wording. \\
\hline
Oversized observation & A single command result of at least $20{,}000$ characters. \\
\hline
Empty or failing streak & Three or more consecutive commands returning no output or an error exit status. \\
\hline
Interpreter call reading no file & Invoking an interpreter (\eg{} Python or Node) to print reasoning without reading a repository file. \\
\hline
Repeated writes to one file & Writing to the same repository file three or more times. \\
\hline
Throwaway file outside repo & Staging work in a file outside the repository tree. \\
\hline
Looping in closing steps & Five or more of the final fifteen commands are repeats. \\
\hline
Command killed by time limit & A command terminated by the harness time limit. \\
\bottomrule
\end{tabular}
\end{table}

On the $300$ held-out pairs, we test whether each of the nine behaviors occurs at least once in a trajectory (its prevalence) using paired McNemar tests. Because shorter trajectories leave fewer opportunities for step-level behaviors to occur, we also compare occurrence rates per $100$ orchestrator steps for the eight step-level behaviors using paired Wilcoxon signed-rank tests (omitting \emph{looping in closing steps}, which evaluates only the final fifteen commands and therefore occurs at most once per trajectory). We apply Holm correction across the tested behaviors within each test family and compute Spearman's $\rho$ between within-pair rate changes and trajectory-length changes.

\textbf{Validation:}
We audit detector precision manually on the $40$ inspected discovery trajectories by checking up to $12$ flagged and $12$ unflagged steps per step-level detector against written inclusion criteria. Six detectors achieve $12/12$ precision, \emph{oversized observation} achieves $8/8$, and \emph{near-repeated command} achieves $10/12$ (with two false positives on directory-scoped searches), while no sampled unflagged step is positive. Note that these step-level checks assess precision rather than recall. Checking \emph{looping in closing steps} across all $40$ inspected trajectories yields $10/10$ precision and $10/13$ recall.

To check consistency independently, GPT-6 Astra labels $60$ held-out trajectories ($30$ pairs) at the trajectory level from a written codebook, blind to detector outputs. Agreement ranges from $\kappa=0.48$ to $1.00$ (median $0.81$). The main discrepancy is \emph{empty or failing streak}, where the annotator marks $6.7\%$ of trajectories positive compared with $18.3\%$ for the detector (precision $0.36$ relative to the annotator), indicating ambiguity in trajectory-level interpretation.

\begin{figure}[ht!]
    \centering
    \includegraphics[width=.8\columnwidth]{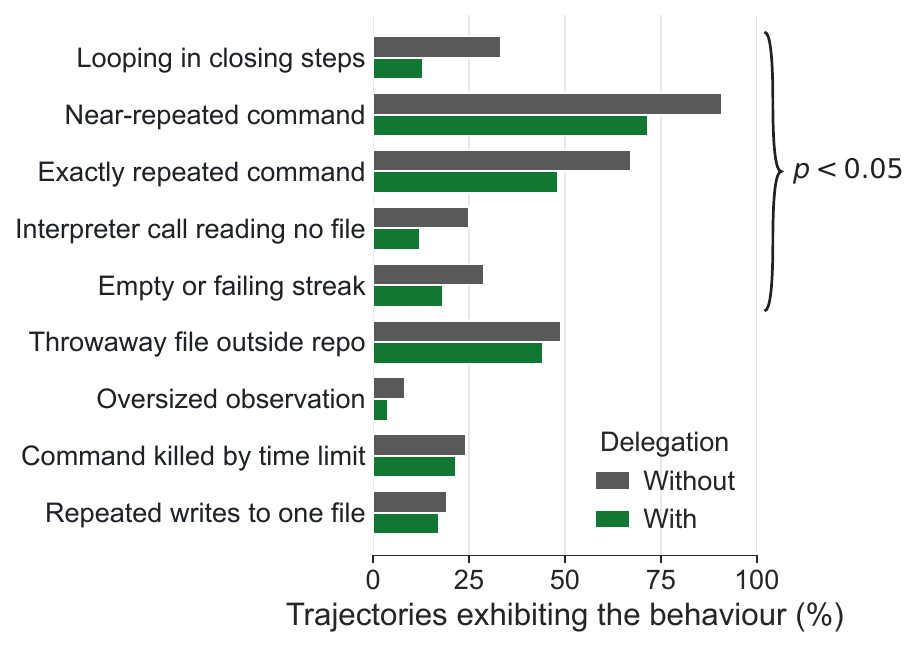}
    \caption{Percentage of held-out trajectories exhibiting each behavior, with and without delegation ($300$ paired instances). The bracket identifies five behaviors with significantly lower prevalence under delegation (paired McNemar tests, Holm correction across nine behaviors, $p_{\mathrm{Holm}}<0.05$).}
    \label{fig:rq4-behaviour-prevalence}
\end{figure}

\textbf{Results:}
On the $300$ held-out pairs, five of the nine behaviors become significantly less prevalent under delegation after Holm correction, and none becomes significantly more prevalent (Figure~\ref{fig:rq4-behaviour-prevalence}).

The largest reductions involve command repetition and closing-step loops. \emph{Near-repeated commands} drop from $91.0\%$ of baseline trajectories to $71.7\%$ with delegation, \emph{exactly repeated commands} drop from $67.3\%$ to $48.3\%$, and \emph{looping in closing steps} drops from $33.3\%$ to $13.0\%$. After normalizing for trajectory length, the step-level repetition rates still fall significantly, from $9.10$ to $5.69$ events per $100$ steps for \emph{near-repeated commands} and from $8.22$ to $4.68$ for \emph{exactly repeated commands} (both $p_{\mathrm{Holm}}\leq0.020$).

Two additional behaviors decrease significantly in both prevalence and step-normalized rate: \emph{interpreter calls reading no file} drop from $25.0\%$ to $12.3\%$ ($1.69$ to $0.72$ per $100$ steps) and \emph{empty or failing streaks} drop from $29.0\%$ to $18.3\%$ ($1.27$ to $0.71$ per $100$ steps, both $p_{\mathrm{Holm}}\leq0.020$). Given the lower annotator agreement on \emph{empty or failing streak}, we interpret its reduction cautiously.

The remaining four behaviors show no statistically significant change. \emph{Throwaway files outside the repo} show no significant change in prevalence ($49.0\%$ vs.\ $44.3\%$) or step-normalized rate ($4.11$ vs.\ $4.17$ per $100$ steps), \emph{oversized observations} fall from $8.3\%$ to $4.0\%$ without surviving Holm correction, and neither \emph{repeated writes to one file} nor \emph{commands killed by time limit} differ significantly.

Even after step normalization, within-pair changes in repetition rates correlate with changes in trajectory length (Spearman $\rho=0.39$ for \emph{exactly repeated commands} and $\rho=0.31$ for \emph{near-repeated commands}, both $p<0.001$). We therefore cannot separate whether delegation directly suppresses repetition or whether shorter trajectories simply terminate before reaching late stages where repetition accumulates and inflates cost.

\begin{takeawaybox}
With delegation, orchestrator trajectories exhibit less looping in closing steps and fewer repeated commands, even after normalizing repetition rates for trajectory length.
\end{takeawaybox}

\subsection{RQ4: Patterns of Delegation}

We next examine how untrained orchestrators delegate: which models they select, which task primitives they assign, and how they scope requests.
\subsubsection{Delegate Selection}

Orchestrators distribute delegations unevenly across the delegate pool, with Qwen3 30B receiving the largest share in all four configurations (Figure~\ref{fig:rq3-delegate-share}). Kimi 2.6 routes $94\%$ of SWE-Bench Pro and $74\%$ of c-CRAB delegations to Qwen3 30B, whereas Haiku 4.5 spreads work more evenly on c-CRAB ($37\%$ Qwen3 30B, $34\%$ Gemma 4 26B, $29\%$ Nemotron 3 Nano).

\begin{figure}[ht!]
    \centering
    \includegraphics[width=.8\columnwidth]{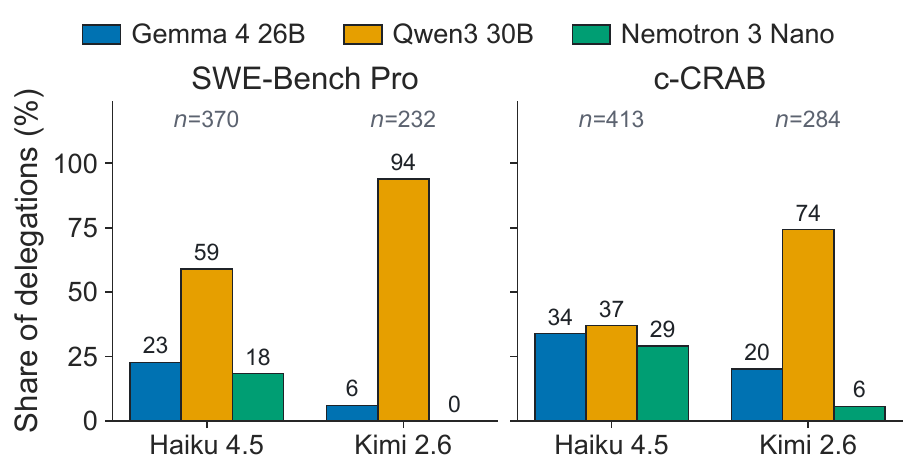}
    \caption{Share of delegations received by each delegate across benchmarks and orchestrators. $n$ is the delegation count across $100$ runs per configuration.}
    \label{fig:rq3-delegate-share}
\end{figure}

Even though we shuffle the order in which delegates appear in the prompt, Qwen3 30B's dominance persists in three configurations (Figure~\ref{fig:rq3-qwen-position}). On SWE-Bench Pro, however, Haiku 4.5's share for Qwen3 30B drops from $74\%$ and $69\%$ in positions $1$ and $2$ to $23\%$ in position $3$, showing that prompt position also influences routing.

\begin{figure}[ht!]
    \centering
    \includegraphics[width=.8\columnwidth]{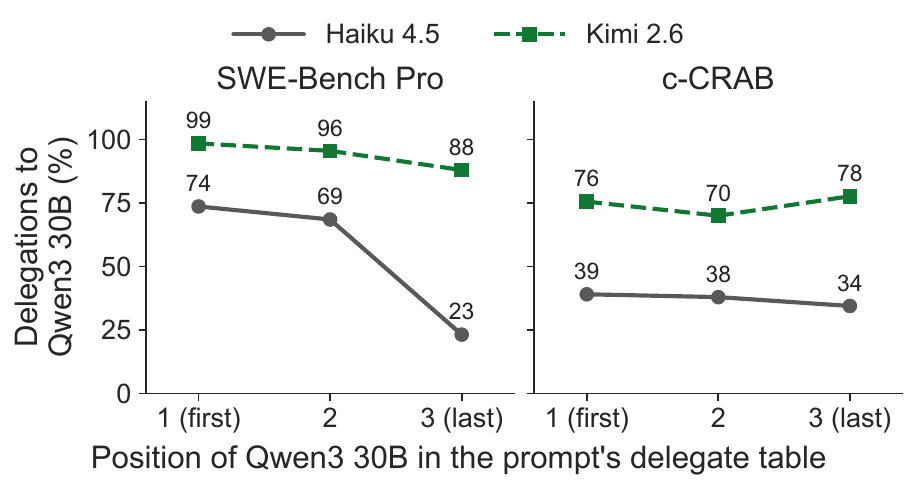}
    \caption{Share of delegations routed to Qwen3 30B.}
    \label{fig:rq3-qwen-position}
\end{figure}

\subsubsection{Task Primitive Selection}

\textsc{ReadSummarize} accounts for $60\%$--$64\%$ of delegations in three configurations (Figure~\ref{fig:rq3-primitive-mix}). \textsc{Locate} appears far more often on SWE-Bench Pro ($18\%$ with Haiku 4.5, $33\%$ with Kimi 2.6) than on c-CRAB ($1\%$ and $2\%$), as c-CRAB supplies the changed files in its diff whereas issue resolution requires locating affected code.

\begin{figure}[ht!]
    \centering
    \includegraphics[width=.8\columnwidth]{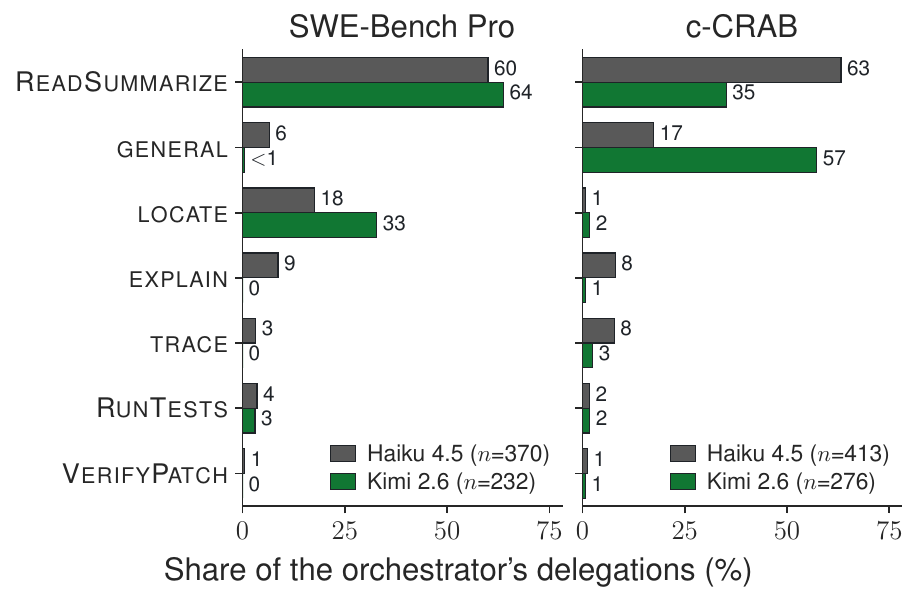}
    \caption{Distribution of delegated task primitives across benchmarks and orchestrators. $n$ denotes delegations with a valid task primitive (excluding $8$ malformed primitive values emitted by Kimi 2.6 on c-CRAB).}
    \label{fig:rq3-primitive-mix}
\end{figure}

On c-CRAB, Kimi 2.6 assigns \textsc{General} to $57\%$ of delegations versus $17\%$ for Haiku 4.5, while its \textsc{ReadSummarize} share drops from $64\%$ on SWE-Bench Pro to $35\%$. Aggregate counts cannot separate whether these subtasks fall outside the six specific primitives or whether Kimi 2.6 simply defaults to \textsc{General}.

\subsubsection{Scope Selection}

Orchestrators typically specify narrow, file-level scopes with a median of one or two paths per request (Figure~\ref{fig:rq3-scope-kind}). An exception is Kimi 2.6 on c-CRAB, where $17\%$ of requests omit the scope.

\begin{figure}[ht!]
    \centering
    \includegraphics[width=.8\columnwidth]{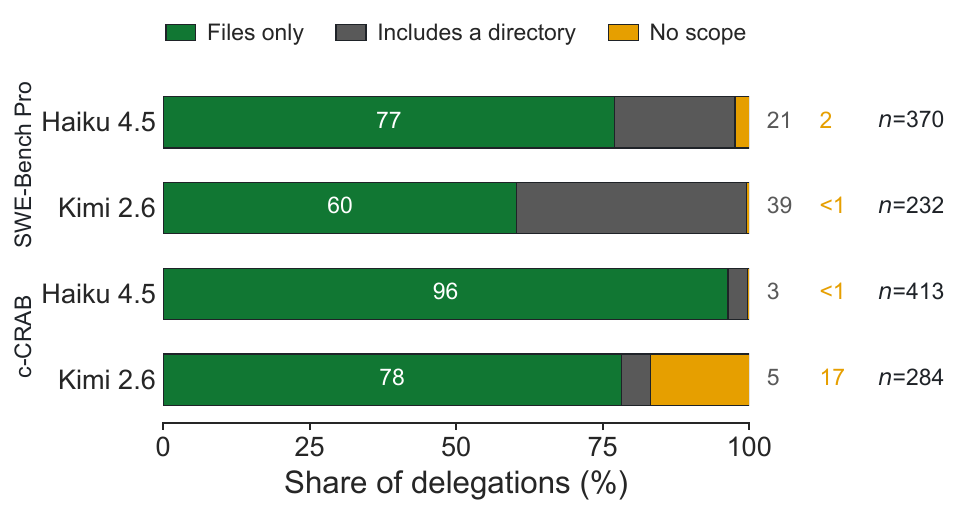}
    \caption{Scope types specified in delegation requests across configurations. 
    }
    \label{fig:rq3-scope-kind}
\end{figure}

Scopes that include a directory are far more common on SWE-Bench Pro ($21\%$ for Haiku 4.5, $39\%$ for Kimi 2.6) than on c-CRAB ($3\%$ and $5\%$), again reflecting c-CRAB's upfront diff. Still, the gap between Haiku 4.5 and Kimi 2.6 on SWE-Bench Pro shows that scoping also depends on the orchestrator.

\begin{takeawaybox}
Without a trained routing policy, orchestrators delegate selectively: they favor specific delegates, adapt task primitives across benchmarks, and usually specify one or two file paths. These patterns depend on both the task and the orchestrator, leaving open whether these choices are optimal.
\end{takeawaybox}

\section{Discussion}
Our results confirm our central hypothesis: training-free, role-free delegation lowers median execution costs by $13.0\%$--$82.6\%$ without statistically significant performance degradation, showing that practical cost savings are achievable without learned routing policies~\cite{Ruan-AOrchestra2026, Cui-Orchestra2026} or hardcoded agent roles~\cite{Zhang-SWEEdit2026}. Below, we interpret why these effects emerge and distill actionable implications for practitioners and researchers.

\subsection{Delegation Changes the Economics of Agent Execution}

Delegation reduces cost primarily by shortening the orchestrator's trajectory rather than substituting cheaper model calls.
Delegate API calls account for only a small fraction of total expenditure, and individual orchestrator steps do not become cheaper. Instead, savings concentrate in late-trajectory steps where accumulated context makes orchestrator calls disproportionately expensive. This complements single-agent turn-control work~\cite{Gao2026more} and evidence of late-stage agent degradation~\cite{kim2026coherence}: delegation achieves shorter, less repetitive trajectories without explicit turn-limiting heuristics. For practitioners, optimizing efficiency therefore requires monitoring trajectory length, context growth, and stopping behavior rather than selecting delegates solely by per-token pricing.

However, the causal mechanism driving shorter trajectories remains unverified. While delegation correlates with less command repetition and less looping in closing steps, these reductions may reflect earlier task termination. Future work should isolate whether delegates curb exploration, supply decisive context earlier, or trigger earlier termination to provide further insights on this \textit{regularization effect}.

\subsection{Delegation Savings Vary with \swe{} Tasks}
Delegation yields divergent savings across benchmarks: median cost reductions reach $13.0\%$--$13.6\%$ on SWE-Bench Pro versus $44.8\%$--$82.6\%$ on c-CRAB. Read-only delegates align closely with code review on c-CRAB, where upfront diffs allow orchestrators to delegate localized scopes. Conversely, SWE-Bench Pro requires broader fault localization, code modification, and validation, demanding wider repository exploration and orchestrator-driven edits. Consistent with role-specialized editing pipelines such as SWE-Edit~\cite{Zhang-SWEEdit2026}, our modest read-only gains on issue resolution suggest that safe, verified write delegation may be needed to unlock larger savings on edit-heavy workflows. In practice, teams can adopt training-free read-only delegation immediately on review and comprehension tasks while pairing it with verification safeguards where RQ1's $7\%$--$15\%$ instance-level outcome flips are costly.

\subsection{Pool Diversity Does Not Yield Routing Diversity}

Providing diverse delegates does not ensure balanced utilization. For example, Kimi 2.6 assigns $94\%$ (SWE-Bench Pro) and $74\%$ (c-CRAB) of delegations to Qwen3 30B, a preference largely robust to prompt position.
Concentrated delegate selection is not inherently inefficient, as Qwen3 30B carried the lowest listed output price and a coding-focused description in the prompt table. However, our setup cannot confirm whether preferred models are genuinely optimal. Practitioners can therefore start with one or two strong, low-cost delegates rather than maintaining large pools that go unused. For researchers, future evaluations should anonymize model identities and run subtasks in parallel to separate true task utility from presentation order, pricing cues, or provider bias.

\subsection{Costs Beyond API}

API-based monetary savings do not directly translate to lower latency or reduced energy consumption. In local or hybrid deployments, delegating work can introduce model-switching latency, extra inference calls, and GPU memory contention that offset trajectory reductions. Conversely, offloading subtasks to smaller local models could yield substantial energy savings. Future work can expand beyond API spend to profile end-to-end latency, power demand, GPU utilization, and concurrency constraints. Overall, evaluating and designing efficient multi-agent \swe{} systems requires looking beyond pricing to the full interplay of trajectory dynamics, task structure, and deployment costs.

\section{Related Work}
\subsection{Multi-Agent Architectures and Efficiency in \swe{} Agents}

Multi-agent architectures divide \swe{} tasks among specialized agents. For example, MetaGPT models a software team with dedicated product manager, architect, engineer, and quality-assurance roles~\cite{Hong2024MGPT}, while CodeAgent coordinates role-playing coder, reviewer, and QA-checker agents across sequential code-review phases~\cite{tang2024-codeagent}. MASAI separates issue reproduction, localization, patch generation, and patch selection across dedicated sub-agents~\cite{arora2024masai}, and USEagent employs a meta-agent that selects among reusable actions for coding, testing, and repair~\cite{applis_unified_2025}. These works demonstrate that task decomposition and specialization can improve performance on repository-level tasks.

Their primary objective, however, is effectiveness rather than cost efficiency through heterogeneous models, and they do not test whether offloading bounded subtasks to cheaper models reduces overall spend. Conversely, recent empirical studies of single-agent \swe{} execution examine turn-control strategies to shorten trajectories~\cite{Gao2026more} and decompose trajectories to diagnose late-stage failure behaviors invisible to outcome metrics~\cite{kim2026coherence}. Studying how cheaper-model delegation interacts with agent trajectories therefore connects multi-agent decomposition with cost-aware model selection.

\subsection{Query Routing and Multi-Step Agent Orchestration}

Cost-aware routing methods reduce costs by selecting between stronger and cheaper models~\cite{chen2023frugalgpt,ong2024routellm}. In these frameworks, however, the routing unit is the standalone user request rather than intermediate subtasks that emerge dynamically during a long-running \swe{} workflow.

More recent work extends model selection into multi-step agent execution along two directions. First, \emph{learned and dynamic orchestration frameworks} jointly decide task decomposition and model selection at runtime. UNO-Orchestra learns task decomposition and routing via supervised fine-tuning and reinforcement learning~\cite{Cui-Orchestra2026}, while AOrchestra dynamically instantiates sub-agents with custom instructions, context, tools, and models, supporting training-free operation alongside supervised fine-tuning for smaller orchestrators~\cite{Ruan-AOrchestra2026}. Policies that rely on training introduce data-collection and retraining overhead whenever tasks or models change, hindering practical adoption in evolving \swe{} workflows where runtime adaptation without training has proved valuable~\cite{xia2025live}. Even in training-free settings, bundling dynamic tool and sub-agent synthesis with model routing makes it difficult to separate the effect of delegation from other architectural changes.

Second, \emph{role-specialized \swe{} delegation} assigns fixed activities to heterogeneous models. SWE-Edit splits repository work between dedicated Viewer and Editor agents and reduces cost while improving issue resolution~\cite{Zhang-SWEEdit2026}. However, its fixed roles restrict applicability to code-editing tasks rather than broader \swe{} activities such as code review.

\textbf{Positioning our work.}
Rather than proposing a learned router or task-specific pipeline, we complement these studies with a controlled empirical evaluation that isolates training-free delegation to cheaper, ephemeral delegates inside a minimal ReAct harness. Holding the frontier model, ReAct loop, and execution environment constant across both settings, we evaluate two distinct \swe{} tasks (issue resolution and code review) and two orchestrators, moving beyond aggregate task performance and cost to examine \emph{why} costs fall and \emph{how} untrained orchestrators delegate.

\section{Threats to Validity}
\textbf{Internal validity.}
Confounders and \llm{} stochasticity may influence trajectories and task outcomes. To isolate delegation, we run paired experiments on identical benchmark instances using the same execution environment, minimal agent harness, budget limits, baseline task primitives, and c-CRAB evaluation setting, while randomly shuffling the delegate table per run to control for position bias. We also set sampling temperature to $0$ across all models. Nevertheless, because we execute a single run per instance to keep experimental costs manageable following similar work~\cite{Gao2026more}, stochasticity may affect the outcomes.

\textbf{External validity.}
Our findings may not generalize to other \swe{} tasks, models, or deployment settings. We mitigate this threat by evaluating two distinct \swe{} tasks (with SWE-Bench Pro also limiting data contamination), both a proprietary and an open-source orchestrator, and three delegates randomly sampled from distinct providers. Nevertheless, our study randomly samples $100$ instances per benchmark, restricts delegates to read-only operations, and uses a fixed three-model pool with $250$-step and \$2 caps, so other task types, pricing structures, or deployment configurations may yield different results.

\textbf{Construct validity.}
We measure task performance with each benchmark's established metric and monetary cost using OpenRouter-billed API spend, which do not capture latency or energy consumption. On c-CRAB, review quality is assessed indirectly via a downstream grading agent (Claude Sonnet 4.6), though applying the identical grading protocol across both settings limits differential bias. For RQ3's behavioral analysis, we reduce overfitting by deriving and freezing rule-based detectors on a $100$-pair discovery set (with hidden costs and randomized arm order) before evaluating $300$ held-out pairs. Because validation relies on single-author inspection and model-based annotation rather than human double-coding, detection errors may remain, and we interpret behavioral findings conservatively.

\textbf{Conclusion validity.}
Because costs and pass rates are non-normal and bounded, we use paired non-parametric tests (McNemar and Wilcoxon signed-rank), paired bootstrap confidence intervals, and Holm correction across multiple comparisons. With $n=100$ instances per configuration, non-significant RQ1 results rule out large performance drops rather than proving strict equivalence, and RQ3's correlation between repetition rates and trajectory length precludes causal claims.

\section{Conclusions}
This study investigated the impact of training-free delegation on task performance, execution cost, and orchestrator behavior in multi-agent \swe{} systems. We conducted controlled experiments across two distinct benchmarks, issue resolution (SWE-Bench Pro) and code review (c-CRAB), comparing agents with and without delegation across two orchestrators and three cheaper, read-only delegates. Delegation significantly reduced median execution costs by $13.0\%$--$13.6\%$ on issue resolution and $44.8\%$--$82.6\%$ on code review, with no statistically significant change in task performance. These savings arose primarily from shorter orchestrator trajectories, accompanied by less command repetition and closing-step looping, rather than cheaper per-step calls or large spending shifted to delegates. We also found that untrained orchestrators delegate selectively, varying delegate choice, task primitives, and scoping across tasks and models. These findings show that training-free delegation can lower \swe{} agent costs without rigid workflows, motivating future work on task-aware delegation, regression safeguards, and efficiency beyond API spend, including latency and energy consumption.

\bibliographystyle{./ieee/IEEETranS}
\bibliography{references}

\end{document}